\documentclass[conference]{IEEEtran}
\IEEEoverridecommandlockouts
\usepackage{cite}
\usepackage{amsmath,amssymb,amsfonts}
\usepackage{amsthm}
\usepackage{algorithm}
\usepackage{algpseudocode}
\usepackage{graphicx}
\usepackage{booktabs}
\usepackage{url}
\usepackage[hidelinks]{hyperref}
\usepackage[font=footnotesize,labelfont=footnotesize,skip=3pt]{caption}

\newcommand{\eStays}{131,695}
\newcommand{\eHosp}{207}
\newcommand{\eMortPct}{9.1}
\newcommand{\eTrain}{67,418}
\newcommand{\eTest}{64,277}
\newcommand{\eTrainHosp}{103}
\newcommand{\eTestHosp}{104}
\newcommand{\eAUROC}{0.795}
\newcommand{\eBMPFreePct}{47}
\newcommand{\eLacFreePct}{19}
\newcommand{\eHepNeverPct}{53}
\newcommand{\eSoundChecks}{2,210}
\newcommand{\eSoundViol}{0}
\newcommand{\eFreeSettledPct}{25}
\newcommand{\eNRosters}{150}
\newcommand{\eRosterN}{30}
\newcommand{\eRosterK}{4}

\newcommand{\eStaticCost}{\$\,448}
\newcommand{\eInfogainCost}{\$\,423}

\newcommand{\eMyopicCost}{\$\,391}

\newcommand{\eLookCost}{\$\,361}
\newcommand{\eStaticDiff}{\$\,87}
\newcommand{\eStaticDiffCI}{\mbox{[80,\,95]}}
\newcommand{\eMyopicDiff}{\$\,30}
\newcommand{\eMyopicDiffCI}{\mbox{[26,\,34]}}

\newcommand{\eSavingPct}{26}
\newcommand{\eSavingStaticPct}{19}

\newcommand{\eRandomAt}{0.31}

\newcommand{\eInfogainAt}{0.34}
\newcommand{\eWBndAt}{0.32}

\newcommand{\eCBndAt}{0.51}

\newcommand{\eBudgetPoint}{\$\,100}
\newcommand{\eHospRosters}{150}

\newcommand{\eHStaticCost}{\$\,432}

\newcommand{\eHMyopicCost}{\$\,378}

\newcommand{\eHLookCost}{\$\,351}

\newcommand{\eCertViolPct}{19}
\newcommand{\eCertCmp}{320}
\newcommand{\eCertGainSmall}{0.24}
\newcommand{\eCertGainLarge}{0.31}
\newcommand{\eSepViolPct}{66}
\newcommand{\eNOptInstances}{40}
\newcommand{\eLookRatio}{1.13}
\newcommand{\eWinner}{\textsc{StallBreak}}
\newcommand{\eWinnerWins}{8 of 8}
\newcommand{\eNPriceDraws}{8}
\newcommand{\eCapLo}{\$\,284}
\newcommand{\eCapHi}{\$\,408}

\newcommand{\eCapGapLo}{\$\,43}
\newcommand{\eSizeLoN}{10}
\newcommand{\eSizeHiN}{40}
\newcommand{\eSizeLoDiff}{\$\,7.0}
\newcommand{\eSizeHiDiff}{\$\,45.2}
\newcommand{\eStallLo}{0.32}
\newcommand{\eStallHi}{0.30}

\newcommand{\eMLo}{\$\,366}
\newcommand{\eMHi}{\$\,357}
\newcommand{\eBigMLo}{\$\,366}
\newcommand{\eBigMHi}{\$\,360}
\newcommand{\eBinAUROCLo}{0.786}
\newcommand{\eBinAUROCHi}{0.795}

\newcommand{\eBinCostLo}{\$\,307}
\newcommand{\eBinCostHi}{\$\,354}

\newcommand{\eMiStays}{51,838}
\newcommand{\eMiSites}{17}
\newcommand{\eMiMortPct}{10.7}
\newcommand{\eMiAUROC}{0.776}

\newcommand{\eMiLookCost}{\$\,232}

\newcommand{\eMiStaticCost}{\$\,333}
\newcommand{\eMiFreeSettledPct}{45}
\newcommand{\eMiSoundChecks}{4,037}
\newcommand{\eMiSoundViol}{0}
\newcommand{\eMiLookRatio}{1.06}
\newcommand{\eMiBMPFreePct}{73}
\newcommand{\eMiRelGain}{7.0}
\newcommand{\eRelGain}{7.6}

\newcommand{\eVarCommit}{\$\,359}
\newcommand{\eVarDepth}{\$\,365}
\newcommand{\eVarCondMarg}{\$\,357}
\newcommand{\eVarCond}{\$\,360}

\newcommand{\eChurnPct}{25.6}
\newcommand{\eChurnEnter}{0.263}
\newcommand{\eChurnDisp}{0.164}

\newcommand{\eChurnDiff}{10.0}
\newcommand{\eChurnCI}{\mbox{[+7.6,\,+12.4]}}
\newcommand{\eChurnN}{2,195}

\newcommand{\eChurnRosters}{2,142}
\newcommand{\eMiChurnPct}{15.5}
\newcommand{\eMiChurnRosters}{465}
\newcommand{\eMiChurnDiff}{4.2}
\newcommand{\eMiChurnCI}{\mbox{[-2.4,\,+10.5]}}
\newcommand{\eHThreeDiff}{+12.2}

\newcommand{\eHThreeAvailPct}{21}
\newcommand{\eMiHThreeDiff}{+2.2}

\newcommand{\eHSixDiff}{+10.0}

\newcommand{\eHTwelveDiff}{+6.5}

\newcommand{\eHTwelveAvailPct}{44}
\newcommand{\eMiHTwelveDiff}{-7.5}

\newcommand{\eLiftSix}{0.037}
\newcommand{\eStepSix}{6.5}

\newcommand{\eMiLiftSix}{0.009}
\newcommand{\eMiStepSix}{4.5}

\newcommand{\eMiChurnN}{288}
\newcommand{\eAdjGap}{-1.1}
\newcommand{\eAdjCI}{\mbox{[-3.4,\,+1.2]}}
\newcommand{\ePermGap}{-8.1}
\newcommand{\ePermCI}{\mbox{[-9.5,\,-6.6]}}
\newcommand{\eRealVsAdjGap}{+11.1}
\newcommand{\eRealVsAdjCI}{\mbox{[+8.8,\,+13.5]}}

\newcommand{\ePermChurnPct}{27.9}
\newcommand{\eReachReal}{7.9}
\newcommand{\eReachAdj}{4.3}

\newcommand{\eNPerm}{20}

\newcommand{\eMiRealVsAdjGap}{+0.7}
\newcommand{\eMiRealVsAdjCI}{\mbox{[-5.2,\,+6.6]}}

\newcommand{\eKTwoDiff}{+15.4}
\newcommand{\eKTwoCI}{\mbox{[+11.9,\,+19.0]}}

\newcommand{\eKTwoRate}{7}

\newcommand{\eKFourVsAdj}{+11.1}

\newcommand{\eKTenDiff}{+8.0}
\newcommand{\eKTenCI}{\mbox{[+6.8,\,+9.3]}}
\newcommand{\eKTenVsAdj}{+8.3}

\newcommand{\eKTenRate}{33}

\newtheorem{proposition}{Proposition}
\newtheorem{lemma}{Lemma}
\newtheorem{theorem}{Theorem}
\newtheorem{definition}{Definition}
\newtheorem{corollary}{Corollary}

\begin{document}

\title{Cost-Aware Test Ordering for Stable Alert Lists\\
Under Missing Clinical Data}

\author{
\IEEEauthorblockN{
Priyanka Siddappa, Muntaqim Ahmed Raju,
Shifat Haider Al Amin, and Ruizhe Ma
}
\IEEEauthorblockA{
University of Massachusetts Lowell, Lowell, MA 01854, USA\\
Email: \{Priyanka\_Siddappa, MuntaqimAhmed\_Raju, 
MdShifat\_AlAmin, Ruizhe\_Ma\}@uml.edu
}
}

\maketitle

\begin{abstract}
A deterioration model is read as a ranking. Staffing is finite, so what
reaches the bedside is a worklist of the few highest-scoring patients. Many
laboratory panels have not resulted when that list is drawn up, fewer than
half of basic metabolic panels six hours into the stay. A result arriving an
hour later can reorder the list, and nothing in the current scores shows
which patients are at risk of moving. This paper asks which of the outstanding panels should
be ordered, and at what cost, so that the composition of the alerted set no
longer depends on anything still missing. Starting from an existing completion
certificate that bounds one patient's score exactly over the possible values
of unmeasured analytes, we lift it to the top-$k$ list and prove that a
settled patient never becomes unsettled as results arrive. We then prove the natural objective is not
adaptively submodular, ruling out the guarantees cost-aware
acquisition usually relies on. The failure is complementarity at the alert boundary, where a
measurement that settles no one on its own can settle several, once rivals have
been tightened. We present \textsc{StallBreak}, an acquisition policy built
on that structure, which acts greedily when a single order pays and searches
pairs when none does.
Across \eStays{} intensive care stays from \eHosp{} hospitals in eICU-CRD and
\eMiStays{} from MIMIC-IV, it settles a roster for \eLookCost{} and
\eMiLookCost{} respectively, against \eStaticCost{} and \eMiStaticCost{} for
the ordering used by prior work, with the same ranking of all eight policies
at both institutions. An information-gain rule of the kind this literature
usually optimises settles about two-thirds as much of a roster under a fixed
budget. These results suggest that where the decision is which patients are
reviewed, measurement is better directed at settling the list than at
sharpening individual predictions.
\end{abstract}


\section{Introduction}

A deterioration model deployed on a ward is rarely consumed one patient at a
time. Staffing is finite, so the model's output becomes a worklist. The charge
nurse reviews the few highest-scoring patients, and everyone below that line
goes unreviewed for the shift. Whether a particular patient's estimated risk
is $0.21$ or $0.28$ matters little if both numbers place them outside the
reviewed set, whereas a change that moves a patient across the line changes
what happens to them. The clinical consequence therefore follows from which
patients fall in the top-$k$ set, more than from how well the underlying
scores are calibrated. In a study of ranking patients for assessment in time-poor units, Blythe et
al. report the same asymmetry: calibration varied across their five
hospitals, while ranking by predicted risk mitigated it \cite{blythe}.

That interacts awkwardly with missing data, the norm in critical care. Panels are ordered according to local practice,
suspicion and workflow, so at any moment many have simply not resulted. Across the \eStays{} eICU-CRD stays
studied here (Section~\ref{sec:setup-exp}), only \eBMPFreePct\% of basic
metabolic panels and \eLacFreePct\% of lactate draws have returned six hours
into the stay. A model
must still produce a list, and does so by treating absent values through
whatever convention it was fitted with, leaving the list contingent on what
has not arrived. Had the outstanding results been available some patients
would have ranked differently, and the current scores do not reveal which.
The alerted set turns over by \eChurnPct\% once the outstanding
panels resolve, and in eICU the patients those late results push onto the list
carry \eChurnDiff{} percentage points more in-hospital mortality than the
patients they displace.

Given a roster of patients, a capacity of $k$ alert slots, and panels that
could still be ordered at known cost, which should be ordered so that the
identity of the alerted set no longer depends on anything still missing, and
how cheaply can that be achieved? We call such a list stable, and the
guarantee establishing it a certificate. Posed this way the problem is one of
sequential acquisition, though its objective departs from the active
feature acquisition literature, whose methods order the
measurement that most improves expected accuracy or maximises information
about the label \cite{eddi,dime,aco,afasurvey}. Neither target fits
here, since accuracy gained on patients comfortably inside or outside the list
buys nothing while a small gain on a patient at the boundary can settle the
whole question.

We take as our starting point the completion certificate \cite{bibm}. For a
model with additive response contributions it bounds the prediction exactly
over every assignment of the unobserved inputs, at a cost linear in the number
missing where enumeration would be exponential (Section~\ref{sec:setup}). That machinery was developed for
a single prediction and used to audit a fixed model \cite{bibm}; here it becomes the inner
loop of an acquisition policy.

The contributions are a certificate for membership in a capacity-constrained
alert list, proved monotone under revelation so that progress is never undone
(Section~\ref{sec:setup}); a proof that the number of settled patients is not
adaptively submodular, together with an account of why the structure fails
(Section~\ref{sec:negative}); the acquisition policy \textsc{StallBreak},
which escapes states where no single order pays by searching pairs, and
never trades away a myopic gain (Section~\ref{sec:algorithm});
and an evaluation against seven baselines on \eStays{} stays from \eHosp{}
hospitals (Sections~\ref{sec:setup-exp}--\ref{sec:results}).

\section{Related Work}

Missing values in clinical prediction have mostly been studied as a problem
for the predictor. Impute-then-regress is consistent for the Bayes predictor
when the imputer and the model are learned together \cite{josse}, and the
Bayes predictor survives missingness shifts whose probability depends only on
what has been observed, which bounds how badly a model suffers where ordering
practice differs across sites \cite{rocken}. Conformal methods extend to
missing covariates with marginal coverage intact but pattern-conditional
coverage lost \cite{zaffran}, and later work recovers validity conditional on
the mask. What all of this calibrates is an estimate for one patient.

A smaller line bounds predictions instead of calibrating them. Exact
certificates exist for nearest-neighbour classifiers \cite{fankoutris} and
for naive Bayes under missing data \cite{bian}; expected predictions of a
logistic regression can be computed against a feature distribution, though
only for that model class and without a finite-sample statement
\cite{khosravi}. Our own completion
certificate \cite{bibm} belongs here, and is what this paper builds on. It
bounds one patient's score exactly over every completion of the unobserved
analytes, and it was used to audit a fixed predictor after the fact. Three
things change once the certified object is membership of a
capacity-constrained list. The patients become coupled, so a per-patient
bound no longer suffices and Proposition~\ref{prop:test} supplies the joint
test; certification becomes the objective of a sequential policy rather than
a one-off diagnostic, which is what raises the adaptive-submodularity
question of Section~\ref{sec:negative}; and the static width ordering of that
earlier work becomes a baseline here, which \textsc{StallBreak} beats by
\eStaticDiff{} \eStaticDiffCI{} per roster.

Buying measurement under cost is the subject of active feature acquisition,
where orders are scored by information gain \cite{eddi,dime} or chosen by
non-myopic oracles \cite{aco}. The area is largely heuristic and short of
formal guarantees, and adaptive stochastic optimization has been proposed as
the route to obtaining them \cite{afasurvey}; Section~\ref{sec:negative} shows
that route is closed for list-level objectives. Benchmarks here also tend to
assume every feature can be retrieved on demand, which overstates what a
policy achieves, and per-patient availability masks built from MIMIC-IV
correct for that \cite{bingham}, much as the treatment of never-drawn
analytes does in this paper.

Deciding which items occupy the top $k$ while paying to reduce uncertainty is
also the subject of best-arm and top-$k$ identification in stochastic
bandits, where sampling continues until the identity of the best arms is
known with prescribed confidence \cite{kaufmann}. The uncertainty there is
stochastic and inexhaustible: an arm can always be pulled again, and the
guarantee is probabilistic. An analyte can be revealed once, after which its
value is known exactly, and the certificate quantifies over every completion
rather than over sampling noise. Uncertain top-$k$ query processing is closer
in object, ranking tuples whose attribute values are not known exactly
\cite{soliman,reprob}, but its semantics are probabilistic and require a
distribution over the unknown values. Certification here assumes none: a
distribution enters only when scoring which order to buy next, never when
deciding that a patient is settled.

Movement in a clinical ranking has been studied mostly as sampling noise
across institutions, giving confidence sets for ranks and for the identity of
the $\tau$-best \cite{mogstad}. Coverage conditional on a selection rule is
available for top-$K$ selection, though it certifies the outcome of each
selected unit rather than which units were selected \cite{jincandes}. Closer
to the present concern are measurements of how far a ranking actually moves:
rank compatibility between successive versions of a risk model \cite{otles},
how far alert lists move under different imputation strategies
\cite{alertlist}, and who is re-ranked when a model gains new data
\cite{reranked}. These measure movement after the fact; the policy here
spends to prevent it.
\section{Alert Lists Under Incomplete Measurement}
\label{sec:setup}

\subsection{Additive scores and exact completion bounds}

A roster consists of patients $i = 1,\dots,n$ competing for $k$ alert slots,
with $k < n$. Each is described by $d$ analytes and scored additively,
\begin{equation}
s(x_i) \;=\; b_0 \;+\; \sum_{j=1}^{d} w_j\!\left[\beta_j(x_{ij})\right],
\label{eq:score}
\end{equation}
where $\beta_j$ assigns analyte $j$ to one of $K$ ordinal bins and
$w_j \in \mathbb{R}^{K}$ holds that analyte's bin contributions. Additivity
over binned measurements is how organ-failure scores are already written. SOFA
is a sum of six organ
sub-scores, each an integer in $\{0,\dots,4\}$ obtained by binning one
measurement \cite{sofa}, and APACHE and SAPS share that shape.

When the list is formed, the analytes of patient $i$ fall into three groups.
Those in $O_i$ have resulted, and those in $U_i$ have not but would return a
value if ordered. The rest were never drawn for this patient and
never will be, so the deployed model scores them through its missing category,
whose contribution is the fitted baseline.

Only $U_i$ is uncertain, and its completions form the Cartesian product
$\prod_{j \in U_i}\{1,\dots,K\}$. Since the extremum of a sum over a product
set is the sum of the extrema,
\begin{align}
s_i^{\mathrm{lo}} &= b_0 + \!\!\sum_{j\in O_i}\!\! w_j[\beta_j] \;+ \!\!\sum_{j\in U_i}\!\! \min_{c} w_j[c],
\label{eq:lo}\\
s_i^{\mathrm{hi}} &= b_0 + \!\!\sum_{j\in O_i}\!\! w_j[\beta_j] \;+ \!\!\sum_{j\in U_i}\!\! \max_{c} w_j[c],
\label{eq:hi}
\end{align}
and each bound is achieved by some completion, at cost $O(|U_i|K)$ instead of
$O(K^{|U_i|})$.

\subsection{Certifying the composition of the list}

Membership of the top-$k$ couples the patients, since whether $i$ is alerted
depends on everyone else's score. Completions of different patients are chosen
independently, so an adversary may push $i$ down and every rival up at once.
A fixed cut-off would not couple them: each patient's own bound would settle
membership. But a cut-off is set to keep alert volume reviewable, so capacity
binds through it, and Section~\ref{sec:results} varies the resulting alert
rate from \eKTwoRate\% to \eKTenRate\%.

\begin{definition}[List certificate]
Patient $i$ is \emph{certified in} if membership of the top-$k$ holds under
every joint completion, \emph{certified out} if exclusion holds under every
joint completion, and \emph{undecided} otherwise.
\end{definition}

\begin{proposition}[Certification test]
\label{prop:test}
Patient $i$ is certified in if and only if
$\bigl|\{j\neq i : s_j^{\mathrm{hi}} \geq s_i^{\mathrm{lo}}\}\bigr| < k$,
and certified out if and only if
$\bigl|\{j\neq i : s_j^{\mathrm{lo}} > s_i^{\mathrm{hi}}\}\bigr| \geq k$.
\end{proposition}

\begin{proof}
The worst joint completion for $i$ sets $i$ to $s_i^{\mathrm{lo}}$ and every
rival to its maximum, which is feasible because completions are chosen
coordinatewise and independently across patients. Under it the rivals
outranking $i$ are exactly those with $s_j^{\mathrm{hi}} \geq
s_i^{\mathrm{lo}}$, so $i$ holds a slot precisely when fewer than $k$ of them
do; the assignment being extremal, no other completion does worse. The second
statement mirrors the first, taking $i$ to $s_i^{\mathrm{hi}}$ and the rivals
to their minima.
\end{proof}

Ties are resolved against certification, and the test runs in
$O(n \log n)$ by sorting the endpoint vectors
once.

\begin{lemma}[Monotonicity under revelation]
\label{lem:mono}
Revealing an analyte never unsettles a settled patient.
\end{lemma}

\begin{proof}
Revealing $j \in U_i$ replaces $[\min_c w_j[c], \max_c w_j[c]]$ by the
realised $w_j[\beta_j]$, which lies inside it, so $s_i^{\mathrm{lo}}$ is
non-decreasing, $s_i^{\mathrm{hi}}$ is non-increasing, and intervals nest
across reveals. In Proposition~\ref{prop:test} the count
$|\{j : s_j^{\mathrm{hi}} \geq s_i^{\mathrm{lo}}\}|$ can only fall, since every
$s_j^{\mathrm{hi}}$ weakly decreases while $s_i^{\mathrm{lo}}$ weakly
increases, so a patient certified in remains so; symmetrically
$|\{j : s_j^{\mathrm{lo}} > s_i^{\mathrm{hi}}\}|$ can only rise, so a patient
certified out remains so.
\end{proof}

Lemma~\ref{lem:mono} makes acquisition well-posed: the number of settled
patients rises monotonically towards the value $Q$ attained once every
orderable panel has been bought.

\subsection{The acquisition problem}

Analytes are ordered in panels, not individually. Writing $\mathcal{P}$ for the panels,
$c_p$ for the price of panel $p$, and $f(\psi)$ for the number of settled
patients in state $\psi$, we seek the policy $\pi$ minimising
\begin{equation}
\mathbb{E}\!\left[\mathrm{cost}(\pi)\right]
\quad\text{subject to}\quad f(\psi^{\pi}) = Q ,
\label{eq:problem}
\end{equation}
minimum expected cost to a settled roster. Maximising settlement under a fixed
budget is the dual and we report that too, but the covering form is the one
that matches the clinical question.

\section{Complementarity at the Alert Boundary}
\label{sec:negative}

Problem~\eqref{eq:problem} is an adaptive stochastic covering problem, and the
usual route to a guarantee runs through adaptive submodularity
\cite{golovin}. If $f$ is adaptive monotone and adaptive submodular, meaning
that for nested partial realizations $\psi \subseteq \psi'$ and every action
$e$ the expected marginal gains satisfy
$\Delta(e \mid \psi) \geq \Delta(e \mid \psi')$, then greedy by gain per unit
cost is within a logarithmic factor of the optimal policy.
Lemma~\ref{lem:mono} supplies adaptive monotonicity. Diminishing returns is
what remains, and it fails.

We tested it directly, sampling nested states that agree on everything they
share and comparing the expected gain of the same order under each. A
violation occurred in \eCertViolPct\% of \eCertCmp{} comparisons, and the mean
gain was \emph{larger} in the more informed state, \eCertGainLarge{} against
\eCertGainSmall. The empirical ratio
$\min(1, \Delta(e\mid\psi)/\Delta(e\mid\psi'))$ has a fifth percentile of
zero, so the adaptive submodularity ratio of Fujii and Sakaue \cite{fujii},
which would otherwise rescue a $1 - e^{-\gamma}$ bound, is vacuous.

Certification couples the roster, since whether one patient is settled turns
on where every rival sits. Early on every interval is wide and overlaps every
other, so tightening one patient leaves them overlapping almost everyone and
settles nobody. Placed later, once the rivals have been pinned down, the same
order can settle several at once, so returns increase where diminishing
returns are assumed.

\begin{proposition}[Non-submodularity]
\label{prop:counter}
The certified count is not adaptively submodular, even with deterministic
outcomes and three patients.
\end{proposition}

\begin{proof}
Take $n=3$ and $k=1$, with $A$ and $B$ each carrying one hidden analyte whose
contribution lies in $[0,10]$ and whose realised value is $0$ with probability
one, and $C$ fully observed at $5$; since the outcomes are deterministic,
every expectation below is an ordinary difference.

With nothing revealed, $A=[0,10]$, $B=[0,10]$ and $C=[5,5]$ settle nobody,
because each patient has a rival whose upper bound reaches its lower bound, so
$f(\psi)=0$; revealing $A$ tightens it to $[0,0]$, which lifts $C$'s lower
bound above $A$'s upper bound and certifies $A$ out, so
$\Delta(e \mid \psi) = 1$. Let $\psi'$ reveal $B$ as well, leaving only $B$
settled and $f(\psi')=1$. Revealing $A$ from there gives $A=[0,0]$,
$B=[0,0]$, $C=[5,5]$, in which $C$ outranks both rivals under every
completion, so all three are settled, $\Delta(e \mid \psi')=2$, and
diminishing returns fails on $\psi \subseteq \psi'$.
\makeatletter
\@topsepadd=0pt
\makeatother
\end{proof}

Revealing $A$ cannot certify $C$ while $B$ is loose, since $B$ alone could still outrank $C$, and the same
reveal certifies $C$ once $B$ has been pinned down. Complementarity of that
kind is a consequence of the capacity constraint alone.

A natural repair replaces the certified count with a coverage-like surrogate,
on the reasoning that pairs of patients, once separated, cannot be separated
twice. The obvious candidate, the number of pairs whose intervals are
disjoint, is worse, with the violation rate rising to \eSepViolPct\%, because
separation requires both endpoints to be tight and so inherits the
complementarity it was meant to remove.

Two consequences follow. A policy scoring each order by the certifications it
produces immediately sees zero gain across the board in the early states
where spending decisions matter most, yet those states are escapable by
a policy willing to look at two orders together, and that is what
Section~\ref{sec:algorithm} exploits.

\section{Acquisition Policies}
\label{sec:algorithm}

\subsection{What is modular, and what that buys}

Although certification is not modular, interval width is. Writing
\begin{equation}
W_i \;=\; \sum_{j \in U_i}\bigl(\max_c w_j[c] - \min_c w_j[c]\bigr),
\label{eq:width}
\end{equation}
revealing analyte $j$ shrinks $W_i$ by exactly $\max_c w_j[c] - \min_c w_j[c]$
whatever else has been revealed and whatever value returns. It bounds
certification from one side.

\begin{theorem}[Exact condition for a settled roster]
\label{thm:suff}
The roster is fully certified if and only if there is a set $T$ with
$|T| = k$ and
\begin{equation}
\min_{i \in T} s_i^{\mathrm{lo}} \;>\; \max_{j \notin T} s_j^{\mathrm{hi}} .
\label{eq:sep}
\end{equation}
When such a $T$ exists it is unique and is the alerted set.
\end{theorem}

\begin{proof}
Suppose \eqref{eq:sep} holds. For $i \in T$ every rival outranking $i$ in
$i$'s worst case lies in $T$, so at most $k-1$ of them do and
Proposition~\ref{prop:test} certifies $i$ in; for $j \notin T$ all $k$
members of $T$ beat $j$ even in $j$'s best case, so $j$ is certified out.
Conversely, suppose the roster is fully certified and let $T$ be the
certified-in set, which has exactly $k$ members because that many are alerted
under any completion. Take $i \in T$ and $j \notin T$ and suppose
$s_i^{\mathrm{lo}} \le s_j^{\mathrm{hi}}$. The completion sending $i$ to its
minimum and $j$ to its maximum is feasible and gives $s_j \ge s_i$, so $j$
ties or beats a patient certified in; since ties are resolved against
certification, $j$ is not certified out, contradicting $j \notin T$.
Uniqueness follows because \eqref{eq:sep} forces $T$ to be the top $k$ by any
point inside the intervals.
\end{proof}

Theorem~\ref{thm:suff} is boundary-local by construction: only the smallest
lower bound inside $T$ and the largest upper bound outside it appear, so
comparisons away from the boundary are irrelevant however wide those
intervals are. The cruder width condition follows as a corollary.

\begin{corollary}[Width is sufficient]
\label{cor:width}
Let $\hat{s}_i = (s_i^{\mathrm{lo}} + s_i^{\mathrm{hi}})/2$ and let
$g = \hat{s}_{(k)} - \hat{s}_{(k+1)}$ be the gap between the $k$-th and
$(k{+}1)$-th largest midpoints. If $\max_i W_i < g$ then the roster is fully
certified.
\end{corollary}

\begin{proof}
Each interval equals $[\hat{s}_i - W_i/2,\ \hat{s}_i + W_i/2]$. Let $T$ hold
the $k$ largest midpoints. For $i \in T$ and $j \notin T$,
$s_i^{\mathrm{lo}} - s_j^{\mathrm{hi}} \geq \hat{s}_i - \hat{s}_j -
\tfrac{1}{2}(W_i + W_j) \geq g - \max_i W_i > 0$, so \eqref{eq:sep} holds.
\end{proof}

Corollary~\ref{cor:width} is loose, since it asks every interval to be
narrower than the boundary gap when Theorem~\ref{thm:suff} shows only two
endpoints matter. What it says is directional, that width reduction near the
boundary buys certification and reduction far from it does not, and
Section~\ref{sec:results} shows that direction alone cannot guide a policy.

\begin{definition}[Contested set]
The contested set $C$ contains every undecided patient together with every
patient whose interval overlaps that of an undecided patient.
\end{definition}

Rivals belong in $C$ because tightening one is often what settles an
undecided patient.

\subsection{Three rules}

We study three policies over the contested set, differing only in how a
candidate order is scored. \textsc{Width-at-boundary} scores an order by
$\Delta W_i(p)/c_p$, which needs no sampling at all.
\textsc{Certification-at-boundary} scores it by expected certifications per
dollar, falling back on width when nothing certifies. \textsc{StallBreak},
in Algorithm~\ref{alg:sb}, scores as \textsc{Certification-at-boundary} does
whenever some single order pays, and searches pairs only when none does.

\paragraph*{Estimating the expectation}
Scoring an order requires the distribution of the value it would return. We
use the empirical bin frequencies of that analyte among training patients who
had it drawn, Laplace-smoothed, and we draw the analytes of a panel
independently. Both are simplifications. The frequencies are marginal and do
not condition on the patient's observed analytes, and independence ignores the
correlation among analytes reported on one panel. A conditional model would give sharper estimates, and
would most likely help the certification-scored policies, which are the ones
consuming them. Since Proposition~\ref{prop:test} and
Theorem~\ref{thm:suff} quantify over all completions, none of the guarantees
depend on it, and a mis-specified sampling model can waste money by
misdirecting acquisition without ever certifying a patient whose membership is
unsettled.

\paragraph*{Cost per decision}
Let $C$ be the contested set, $P$ the panel count, $m$ the samples per
candidate and $M$ the pair-search pool. A sample shifts one patient's
endpoints in $O(1)$ and recertifies in $O(n \log n)$, so a step costs
$O(|C| P m\, n \log n)$ for the solo pass and a stalled step adds
$O(M^2 m\, n \log n)$ for the pairs. We use $m = 5$ and $M = 14$ throughout,
and Section~\ref{sec:results} varies both.

\begin{algorithm}[t]
\caption{\textsc{StallBreak} acquisition}
\label{alg:sb}
\begin{algorithmic}[1]
\Require bins $B$, free mask $F$, orderable mask $A$, panels $\mathcal{P}$
with prices $c_p$, capacity $k$, budget $\mathcal{B}$, samples $m$
\State $R \gets F$;\ $\mathrm{spend} \gets 0$
\While{$f(R) < Q$ \textbf{and} $\mathrm{spend} < \mathcal{B}$}
  \State $C \gets \textsc{Contested}(s^{\mathrm{lo}}, s^{\mathrm{hi}}, k)$
  \State $\mathcal{A} \gets \{(i,p) : i \in C,\ p$ outstanding for $i\}$
  \State $v_a \gets \widehat{\Delta f}(a)/c_a$ for each $a \in \mathcal{A}$
         \Comment{$m$ samples}
  \If{$\max_a v_a > 0$}
    \State $S \gets \{\arg\max_a v_a\}$ \Comment{myopic gain exists}
  \Else
    \State $\mathcal{A}' \gets$ top $M$ of $\mathcal{A}$ by
           $\Delta W_i(p)/c_p$
    \State $S \gets \arg\max_{\{a,b\} \subseteq \mathcal{A}'}
           \widehat{\Delta f}(a,b)/(c_a + c_b)$
    \If{$\widehat{\Delta f}(S) = 0$}
      \State $S \gets \{\arg\max_{a} \Delta W_i(p)/c_p\}$
    \EndIf
  \EndIf
  \ForAll{$a \in S$}
    \State order $a$; update $R$, $\mathrm{spend}$, $s^{\mathrm{lo}}$,
           $s^{\mathrm{hi}}$
  \EndFor
\EndWhile
\State \Return certified list, undecided remainder, $\mathrm{spend}$
\end{algorithmic}
\end{algorithm}

When a pair is chosen, both halves are ordered. Committing to only the first buys a reveal whose
value lies in the half never purchased, and under a tight budget that costs
more than acting myopically. The pruning on line~9 then applies to the pair search
alone, since width per dollar predicts poorly which orders certify, for the
reason Section~\ref{sec:results} documents; an earlier version that pruned
both searches lost roughly a fifth of what a budget could settle.

\begin{proposition}
\label{prop:dominance}
At any state where some single order has positive expected gain,
\textsc{StallBreak} selects the same order as \textsc{Certification-at-%
boundary}. The pair search is reached only in states where every single order
has zero estimated gain.
\end{proposition}

\begin{proof}
Immediate from the branch on line~6: the pair search is unreachable when
$\max_a v_a > 0$, and in that branch both rules maximise the same quantity
over the same candidate set.
\end{proof}

Proposition~\ref{prop:dominance} is a statement about a single step rather
than a trajectory, since the two policies diverge once they have made
different reveals. It does, however, pin down where any difference between
them can come from. It is entirely the stalled states, where
Section~\ref{sec:negative} said the myopic rule is blind.

\section{Experimental Setup}
\label{sec:setup-exp}

\subsection{Data}

We used the eICU Collaborative Research Database v2.0 \cite{eicu}, a
multi-centre record of adult critical care across the United States.
Restricting to stays of at least $24$ hours with a recorded hospital outcome
left \eStays{} ICU stays from \eHosp{} hospitals, with in-hospital
mortality of \eMortPct\%. Hospitals were split disjointly into \eTrainHosp{}
training and \eTestHosp{} evaluation sites, \eTrain{} and \eTest{} stays.

The alert list was formed at hour six and the label was in-hospital mortality.
Analytes resulting within six hours were free; those resulting between six and
twenty-four hours were orderable at their panel's price; those with no value in
either window were never drawn and remained unknown. Availability varies
strongly, from basic chemistry, which has usually returned, to lactate and
troponin, which usually have not, and to the hepatic panel, never drawn at all
for \eHepNeverPct\% of stays.

Panels follow the groupings in which laboratories report and bill, and prices
are representative US Medicare Clinical Laboratory Fee Schedule rates for the
corresponding CPT codes. Because those rates are revised annually and vary by
carrier, Section~\ref{sec:results} perturbs every price by up to a factor of
two.

\subsection{Model}

The risk model was the additive binned logistic regression of
\eqref{eq:score} with $K=5$ bins per analyte and a ridge penalty chosen by
hospital-grouped four-fold cross-validation inside the training sites. Age was
carried as an always-observed covariate and never entered a completion set. On
held-out hospitals the model attains an AUROC of \eAUROC, within the range
reported for laboratory-only severity scores on this database and below a
gradient-boosted model on the full record. That gap is the price of
additivity, which \eqref{eq:score} needs for the completion bound to be
exact \cite{bibm}. Certificates concern agreement with
the model's own complete-data output and not with the outcome, so nothing here
requires a strong model, though a sharper one separates patients further and
needs less measurement to settle a roster.

\subsection{Rosters, policies and metrics}

Rosters were \eNRosters{} disjoint groups of
\eRosterN{} patients competing for \eRosterK{} slots, drawn from the evaluation pool. They are disjoint so the bootstrap over them is valid. Because rosters built this way pool patients across
sites, we replicated everything within single hospitals as well.

Four policies differed only in which orders they considered and how they
scored them. \textsc{Myopic certification} scores every
outstanding order on the roster. \textsc{Certification-at-boundary} scores
only orders for contested patients, which is cheaper per step and cheaper
overall.
\textsc{StallBreak} is the second plus the pair search of
Algorithm~\ref{alg:sb}, and by Proposition~\ref{prop:dominance} the two
coincide except in stalled states. \textsc{Width-at-boundary} replaces the
sampled score with deterministic width reduction over the same contested set.

Besides those we ran four reference policies. \textsc{Random ordering} buys
outstanding panels in a random sequence, fixing the price of no targeting at
all. \textsc{Cheapest-panel-first} always buys the least expensive outstanding
panel, the natural cost-only heuristic, and ignores what an order would
settle. The \textsc{static width} ordering of our earlier
completion-certificate work \cite{bibm} ranks panels once by expected
interval-width reduction per dollar and never revises that ranking as results
arrive. The \textsc{information-gain} rule scores each order by the expected
reduction in the predicted label's entropy per dollar; this is the objective
active feature acquisition standardly optimises \cite{eddi,dime,afasurvey},
and including it tests directly whether a label-accuracy criterion serves list
certification.
The primary metric was cost to a fully settled
roster, with bootstrap intervals over rosters; we also reported settled fraction
against budget, wall-clock time, and the ratio to a clairvoyant optimum found
by exhaustive search on small rosters.

\section{Results}
\label{sec:results}

\subsection{What an unsettled list costs}
That the identity of the alerted set is what carries the clinical consequence
is testable. For each of \eChurnRosters{} eICU rosters and \eMiChurnRosters{}
in MIMIC-IV we formed the list a unit would act on at hour six and the list the
same model produced once every orderable panel had resulted; the two differed
by \eChurnPct\% of the alerted set in eICU and \eMiChurnPct\% in MIMIC-IV.
That turnover was not neutral. Observed in-hospital mortality among the
\eChurnN{} patients late results pushed onto the eICU list was \eChurnEnter{}
against \eChurnDisp{} for those they displaced, \eChurnDiff{} percentage
points \eChurnCI{}. Since a patient enters only because their outstanding labs
resulted worse than the model assumed, the gap invites the objection that any
reshuffle of similar size in the same stretch of the ranking would produce
it.

Two controls on the same rosters answer it. Pushing the alert boundary
down as many places as the churn moved patients, a swap decided wholly by
information in hand, shifted mortality by \eAdjGap{} points \eAdjCI{}. Lending
each patient another's late-result correction while keeping their own hour-six
score, \eNPerm{} draws per roster, reshuffled slightly more of the list,
\ePermChurnPct\% against \eChurnPct\%, yet produced a gap of \ePermGap{}
points \ePermCI{}, opposite in sign to the real one.
The real swap beats the boundary move by \eRealVsAdjGap{} points
\eRealVsAdjCI{} while admitting from further back in the ranking,
mean hour-six rank \eReachReal{} of thirty against \eReachAdj{}, making that
contrast a conservative one.

The size of that gap is not a constant of the method. Two measured quantities
govern it: how much resolving the outstanding panels improves the ranking, and
how steeply mortality rises across the alert boundary. Resolving the panels
lifts AUROC by \eLiftSix{} in eICU against \eMiLiftSix{} in MIMIC-IV, and the
mortality step across the boundary is \eStepSix{} points against \eMiStepSix{}
over half a standard deviation of score. Both fall as the decision point moves
later, in both databases.

MIMIC-IV sits at the dense end of that range, where the product of the two
puts its expected gap near a sixth of eICU's with \eMiChurnN{} boundary
crossings to measure it. It comes out at \eMiChurnDiff{} points
\eMiChurnCI{}, and there the real swap cannot be told apart from a plain
boundary move, \eMiRealVsAdjGap{} points \eMiRealVsAdjCI{}, separating only
against the permutation. The clinical cost is
therefore an eICU result with a measured boundary condition rather than a
property of the method.

Two sweeps each vary one thing, holding the patients and the rosters fixed.
Moving the decision point varies only what has resulted, and in eICU the gap
tracks it, \eHThreeDiff{} points at hour three, \eHSixDiff{} at six and
\eHTwelveDiff{} at twelve, none crossing zero, as mean analyte availability rises from
\eHThreeAvailPct\% to \eHTwelveAvailPct\%; in MIMIC-IV it spans zero at all
three, \eMiHThreeDiff{} points against \eMiHTwelveDiff{}.

The second varies the capacity, moving the alert rate from \eKTwoRate\% of a
roster to \eKTenRate\%. The eICU gap excluded zero at all five capacities,
falling from \eKTwoDiff{} points \eKTwoCI{} at two slots to \eKTenDiff{}
\eKTenCI{} at ten. Most of that fall comes from the boundary
sliding into a flatter stretch of the distribution while the information
holds, and the contrast against the boundary move stays between \eKTenVsAdj{} and
\eKFourVsAdj{} points over the same range and excludes zero at every capacity.
MIMIC-IV separated from zero at none of the five, its contrast clearing zero at
one.

The certificate flagged every patient whose membership later changed, in both
databases, and \eSoundViol{} of \eSoundChecks{} certified decisions
disagreed with the complete-data list; Lemma~\ref{lem:mono} and
Proposition~\ref{prop:test} require both, so these check the implementation.

\subsection{Cost to a settled roster}
\begin{table}[t]
\centering
\caption{Cost to certify a roster of \eRosterN{} competing for \eRosterK{}
slots, over \eNRosters{} disjoint rosters. Differences are paired against
\textsc{StallBreak}; positive favours \textsc{StallBreak}. The budget column
is the fraction settled at \eBudgetPoint.}
\label{tab:cost}
\scriptsize
\setlength{\tabcolsep}{3.5pt}
\begin{tabular}{lrrrr}
\toprule
Policy & USD & Paired diff. & @\,budget & s/roster \\
\midrule
Random & 488 & +127 \footnotesize[+120,+134] & 0.31 & 0.03 \\
Cheapest-first & 477 & +116 \footnotesize[+108,+123] & 0.29 & 0.03 \\
Static width  & 448 & +87 \footnotesize[+80,+95] & 0.32 & 0.02 \\
Information gain & 423 & +62 \footnotesize[+55,+69] & 0.34 & 0.46 \\
Width-at-bnd. & 405 & +44 \footnotesize[+38,+49] & 0.32 & 0.04 \\
Myopic cert. & 391 & +30 \footnotesize[+26,+34] & 0.51 & 0.56 \\
Cert.-at-bnd. & 372 & +10 \footnotesize[+7,+14] & 0.51 & 0.54 \\
\textsc{StallBreak} & 361 & --- & 0.51 & 1.10 \\
\bottomrule
\end{tabular}
\end{table}

Table~\ref{tab:cost} gives the comparison. \textsc{StallBreak} settles a
roster for \eLookCost, against \eStaticCost{} for the static width ordering
and \eMyopicCost{} for myopic certification scoring. The paired differences
are \eStaticDiff{} \eStaticDiffCI{} and \eMyopicDiff{} \eMyopicDiffCI, both
excluding zero. \textsc{StallBreak} and \textsc{Certification-at-boundary}
differ only in stalled states (Proposition~\ref{prop:dominance}), so the
separation between those two in Table~\ref{tab:cost} is what the pair search
contributes.

Against the cheapest order set that settles a roster when every value is known
in advance, a clairvoyant bound no adaptive policy can beat,
\textsc{StallBreak} comes in at \eLookRatio{} over \eNOptInstances{} small
rosters solved exactly, well inside the logarithmic factor adaptive
submodularity would have delivered had it applied.

\subsection{Behaviour under a fixed budget}
\begin{figure}[t]
\centering
\includegraphics[width=\columnwidth]{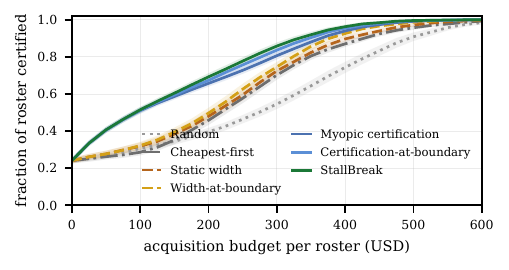}
\caption{Settled fraction against budget, with 95\% bands.}
\label{fig:budget}
\end{figure}

Fig.~\ref{fig:budget} gives the budget-constrained view.
\textsc{Width-at-boundary} is attractive because it is exact and needs no
sampling, yet it settles \eWBndAt{} of a roster at \eBudgetPoint{} against
\eCBndAt{} for the certification-scored rules, and at that budget it is no
better than random ordering at \eRandomAt. Spending width where the boundary is crowded spreads
reduction thinly across many patients and finishes none of them; the deficit
closes only as the budget approaches what full settlement costs, which is why
the same rule looks adequate in Table~\ref{tab:cost}. Width is a sound bound,
as Theorem~\ref{thm:suff} shows, but it works poorly as an acquisition
objective.

\subsection{Replication within sites and at a second institution}
On \eHospRosters{} rosters drawn within individual sites, every policy cost
slightly less and the ordering was unchanged:
\textsc{StallBreak} settles a site roster for \eHLookCost{} against
\eHMyopicCost{} for myopic scoring and \eHStaticCost{} for the static width
ordering.

\begin{table}[t]
\centering
\caption{Cost to certify a roster of \eRosterN{} competing for \eRosterK{}
slots, in two databases. Bracketed figures are bootstrap 95\% intervals over
disjoint rosters.}
\label{tab:cohorts}
\scriptsize
\setlength{\tabcolsep}{4pt}
\begin{tabular}{lrr}
\toprule
Policy & eICU-CRD & MIMIC-IV \\
\midrule
Random & 488 \footnotesize[475,502] & 402 \footnotesize[387,416] \\
Cheapest-first & 477 \footnotesize[462,491] & 362 \footnotesize[345,379] \\
Static width  & 448 \footnotesize[435,462] & 333 \footnotesize[316,349] \\
Information gain & 423 \footnotesize[410,437] & 320 \footnotesize[307,333] \\
Width-at-bnd. & 405 \footnotesize[392,417] & 288 \footnotesize[275,302] \\
Myopic cert. & 391 \footnotesize[378,403] & 250 \footnotesize[238,262] \\
Cert.-at-bnd. & 372 \footnotesize[359,384] & 238 \footnotesize[227,250] \\
\textsc{StallBreak} & 361 \footnotesize[348,374] & 232 \footnotesize[221,244] \\
\bottomrule
\end{tabular}
\end{table}

Everything above comes from one database, so we repeated the whole
evaluation on MIMIC-IV \cite{mimic}: \eMiStays{} ICU stays from a single
academic centre, \eMiSites{}
care units, in-hospital mortality \eMiMortPct\%, with the same six-hour
decision point, the same panels and the same twenty-four-hour window. The
model was retuned on MIMIC instead of carried over, reaching an AUROC of
\eMiAUROC{} on held-out care units. Certificates were again sound:
\eMiSoundViol{} disagreements in \eMiSoundChecks{} certified decisions.

The two institutions do not order alike. Where eICU has returned
\eBMPFreePct\% of basic metabolic panels at hour six, MIMIC has returned
\eMiBMPFreePct\%, so \eMiFreeSettledPct\% of a MIMIC roster is settled for
free against \eFreeSettledPct\% in eICU and certification is cheaper throughout.
Table~\ref{tab:cohorts} shows the same ordering of
all eight policies in both databases, with the saving over myopic scoring at
\eRelGain\% in eICU against \eMiRelGain\% in MIMIC, and
\textsc{StallBreak} comes within \eMiLookRatio{} of the clairvoyant optimum
on MIMIC against the \eLookRatio{} it manages on eICU while winning all
\eNPriceDraws{} price perturbations in both.

\subsection{What the advantage depends on}
\label{sec:size}

\begin{figure}[t]
\centering
\includegraphics[width=\columnwidth]{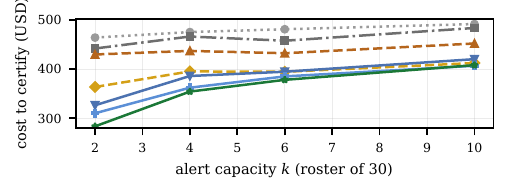}
\caption{Cost to certification as the alert capacity $k$ varies; policies and
styles as in Fig.~\ref{fig:budget}.}
\label{fig:cap}
\end{figure}

Holding the alert rate fixed and varying the number of patients, the saving
grows from \eSizeLoDiff{} on rosters of \eSizeLoN{} to \eSizeHiDiff{} on
rosters of \eSizeHiN{}, excluding zero at every size, while staying between
six and nine per cent of what the myopic rule spends. What decides whether
searching pairs is worth its cost is the alert rate. The share of stalled
decision points sits between \eStallHi{} and \eStallLo{}
with no trend in either cohort, so the pair search pays off at every size,
whereas \textsc{StallBreak}'s margin over myopic scoring is widest at $k=2$,
where it saves \eCapGapLo, and has closed by $k=10$. Fig.~\ref{fig:cap} shows
certification growing dearer across that range, from \eCapLo{} to \eCapHi{},
since a larger alert list has more boundary to pin down.

 We also varied prices. Perturbing every panel price by a
factor drawn uniformly from $[0.5, 2]$ over \eNPriceDraws{} repetitions left
\eWinner{}
cheapest in \eWinnerWins{} draws.

\subsection{Objective, hyperparameters and design choices}
The information-gain rule is the one baseline a practitioner would reach for
by default, and it is the slowest of all of them to settle a roster, needing
\eInfogainCost{} against \eLookCost{} for \textsc{StallBreak} and settling
only \eInfogainAt{} of a roster at \eBudgetPoint{}. It shares the sampling
model, the draw count and the contested-set machinery with the
certification-scored policies, so the objective is the only component that
differs. Neither hyperparameter matters much, $m$ from 2 to 20 moving the cost
from \eMLo{} to \eMHi{} and $M$ from 6 to 20 moving it from \eBigMLo{} to
\eBigMHi.

Binning does matter, and what it trades is prediction against certification.
Finer bins predict better, lifting AUROC from \eBinAUROCLo{} at $K{=}3$ to
\eBinAUROCHi{} at $K{=}5$, while making certification dearer for every policy,
from \eBinCostLo{} to \eBinCostHi{} for \textsc{StallBreak}, because each
additional bin widens the range an unobserved analyte can contribute. The same
trade-off appears in MIMIC-IV. We selected $K$ by cross-validated AUROC to
keep the model specification independent of the acquisition results, which
makes the costs reported here conservative. Of four structural choices in
Algorithm~\ref{alg:sb} replaced in turn over 80 disjoint rosters, three ran
against the intuition behind them: conditioning the sampling model costs
\eVarCond{} against \eVarCondMarg{} for the marginal version, a paired
difference that excludes zero; ordering only the first half of a chosen pair
costs \eVarCommit{}, within noise of the full policy; and extending the
lookahead to triples is worse, at \eVarDepth.

\section{Discussion}

Across both databases the panels worth buying are those that can still
change the composition of the list, and identifying them is worth between a
fifth and a third of what a static ordering spends. For this decision, that contradicts the premise the acquisition literature
shares, that the measurement worth buying is the one carrying most information
about the label \cite{eddi,dime}.

Active feature acquisition is normally posed per instance, and its guarantees, where they
exist, rest on diminishing returns. As soon as the decision is a ranking under
capacity that structure disappears, and it disappears for a reason that will
recur wherever a shared threshold couples the instances: transplant
allocation and fraud review queues.

In eICU, patients moved onto the list by late results had \eChurnDiff{}
percentage points \eChurnCI{} higher in-hospital mortality than those they
displaced. Whether acting on a settled list changes outcomes or staffing
requires prospective evaluation. Prices also vary across payers and health
systems; we use US
Medicare Clinical Laboratory Fee Schedule rates. Perturbing every panel price
by a factor drawn uniformly from $[0.5, 2]$ left \eWinner{} cheapest in
\eWinnerWins{} draws, supporting its advantage across the tested range, though
absolute costs remain schedule-dependent.

Both databases are from American ICUs in a similar period. We have not
evaluated European or Asian cohorts. The clinical cost of
list turnover also varies with the cohort and decision point. It is large in
eICU and grows when the decision point moves earlier, but in MIMIC-IV the
estimate is smaller and distinguishable from zero only against the permuted
control. This pattern is consistent with the two quantities measured in
Section~\ref{sec:results}: ranking improvement after panels resolve and the
mortality change across the alert boundary.

Our experiments are retrospective: an order reveals a value already in the
record, without modeling turnaround. This makes slow assays appear cheaper; a
panel that settles the list in twenty minutes may be worth more than one
taking four hours, potentially changing the policy ranking. Ordering is also
confounded: a lactate was drawn because someone was worried, so the orderable
set is not independent of severity.

Additivity is needed for the bound to be exact, which excludes the
gradient-boosted and recurrent models that often outperform it on ICU
prediction. Two routes would extend the framework, with different costs. A
tree ensemble admits interval bounds by propagating the unobserved
coordinates through each tree and summing the per-tree extrema; this is sound
but loose whenever trees split on the same missing variable, so the
certificate would certify fewer patients than necessary and the policy would
overspend rather than mis-certify. A recurrent model admits no such
decomposition, and a usable bound would need either a Lipschitz argument over
the input sequence or a sampling relaxation that trades exactness for
coverage, forfeiting the worst-case guarantee that motivates the certificate
in the first place. How loose either becomes is an empirical question we have
not settled, and it is the most consequential limit on where this method can
be used today.

Certification also concerns agreement with the
model's own complete-data output, so a certified list is stable, which is not
the same as correct, and the machinery will certify the lists of a badly
mis-specified model just as readily.

\section{Conclusion}

We lifted exact completion bounds from individual predictions to
the composition of a capacity-constrained list, showed that the resulting
objective lacks the diminishing-returns structure acquisition algorithms
usually rely on, and used that failure to design a policy that acts in the
states where a myopic rule stalls. In eICU it settles a roster for \eSavingPct\% less than random ordering and
\eSavingStaticPct\% less than a static width ordering, by wider margins in
MIMIC-IV. Its saving over myopic certification scoring is near-identical, \eRelGain\% against \eMiRelGain\%, at two
institutions whose ordering practice differs by nearly a factor of two. Whether that boundary structure can be used to recover a
guarantee, and not only a better policy, remains open, as does extending
exact certification beyond additive models.

\setlength{\itemsep}{-1pt}

\end{document}